\makeatletter
\declare@file@substitution{revtex4-1.cls}{revtex4-2.cls}
\makeatother

\documentclass[twocolumn]{aastex631}
\usepackage{amsmath}
\usepackage{graphicx}

\shorttitle{Inverse Cascade}

\begin{document}

\title{Inverse Kinetic-Energy Cascade in Periodic, Velocity-driven Weak  Magnetohydrodynamic Turbulence}


\author{Jungyeon Cho}
\affiliation{Department of Astronomy and Space Science, Chungnam National University, Daejeon, Republic of Korea}
\email{jcho@cnu.ac.kr}


\author{A. Lazarian}
\affiliation{Astronomy Department, University of Wisconsin-Madison, Madison, USA}
\email{alazarian@facstaff.wisc.edu}

\begin{abstract}

We numerically investigate inverse kinetic-energy transfer in velocity-driven weak three-dimensional magnetohydrodynamic (MHD) turbulence in a periodic domain and its effect on the kinetic–magnetic energy ratio. In weak MHD turbulence, an outer-scale Alfv\'enic perturbation requires many interactions with counterpropagating perturbations to complete energy cascade, corresponding to a
large
 parallel interaction length $L_{cas}$ that can exceed the parallel box size $L_{box}$. In the Fourier-driven simulations studied here, the ratio $L_{box}/L_{cas}$ provides a useful ordering parameter for the transition to a state with a strong large-scale kinetic excess. When this ratio is sufficiently small, perpendicular velocity in the global $k_\|=0$ plane undergoes inverse transfer and accumulates at the largest available scale, whereas  velocity and magnetic components with $k_\| \neq 0$ remain much closer to Alfv\'enic equipartition. 
 The transition is not determined by $ L_{box}/L_{cas} $  alone. A reference calculation in which the global $k_\|=0 $ velocity is excluded from the forcing shows no appreciable inverse transfer, despite otherwise similar parameters. 
  Thus, in the Fourier-driven systems studied here, the finite-box ordering must be accompanied by direct population of a long-parallel-coherence velocity component. 
 Our 
   three forcing-scale sequences give overlapping transition intervals, consistent with a transition at \(L_{\rm box}/L_{\rm cas}\) of order a few tenths, although the present sampling does not establish a universal critical value.
  These results establish the numerical inverse-transfer phenomenology and its dependence on box size, driving scale, and Alfv\'en Mach number; the companion theoretical paper develops its local-field interpretation and the saturation of the resulting velocity condensate.

\end{abstract}


\section{Introduction} \label{sec:intro}
Magnetized turbulence is ubiquitous in astrophysical fluids. 
In this paper, we numerically investigate inverse cascade and energy equipartition in turbulence threaded by a strong mean magnetic field.
To be specific, we focus on magnetized turbulence in which the Alfv\'en speed of the mean magnetic field ($V_A \equiv B_0/\sqrt{4 \pi \rho}$) is larger than the
rms velocity of turbulence ($v$). Here, $B_0$ is the strength of the mean magnetic field and $\rho$ is the density.

In highly conducting astrophysical plasmas microscopic magnetic diffusivity is very small, so magnetic tension strongly influences motions transverse to a mean magnetic field.
 In a turbulent medium, however, detailed magnetic connectivity should not be regarded as permanently frozen: stochastic field-line wandering and turbulent reconnection continually change which fluid elements remain
  magnetically connected. 
 Alfv\'enic perturbations nevertheless propagate along the local magnetic field, and nonlinear interaction between counterpropagating perturbations remains the essential mechanism of the Alfv\'enic cascade \citep{Kraich65}.

Depending on the strength of the nonlinear interaction, there can be two types of turbulence.
 In `strong' magnetohydrodynamic (MHD) turbulence,  nonlinear interaction during the collision is sufficiently strong and one collision is enough to complete energy cascade.
 On the other hand, in `weak' MHD turbulence, 
 a single collision produces only a small distortion, so many encounters are required before the perturbation cascades appreciably.
 We can quantify it as follows (see \citealt{GS95} for details; see also \citealt{Lazarian_1999}).
In the presence of a strong mean magnetic field, two physically meaningful time scales
exist: the hydrodynamic time scale and the wave-crossing time scale. 
On the driving scale, the former is equal to the eddy turnover time ($\sim l_{inj,\bot}/v$) and the latter the duration of wave-wave collision  ($\sim l_{inj,\|}/V_A$), where $l_{inj,\|}$ and $l_{inj,\bot}$ are parallel and perpendicular sizes of an outer-scale eddy.
Here,
parallel ($\|$) and perpendicular ($\bot$) directions are taken with respect to the mean magnetic field. 
In strong MHD turbulence, the former time scale is similar to the latter  one (i.e., $\chi\equiv vl_{inj,\|} /V_Al_{inj,\bot} \sim 1$) and one collision is enough to complete energy cascade.
On the other hand, in weak MHD turbulence, the former is greater than the latter (i.e., $ \chi\equiv v l_{inj,\|} /V_Al_{inj,\bot} < 1$) and the duration of collision is too short to complete energy cascade, which means many collisions are necessary.

Theoretically and numerically, the more studied is strong MHD turbulence, in which $\chi  \sim 1$.
Goldreich \& Sridhar (\citeyear{GS95}) developed a theory of  MHD turbulence in this regime, which predicts
a Kolmogorov spectrum and a scale-dependent anisotropy:
\begin{equation}
  E(k) \propto k^{-5/3} {\mbox ~~~and~~~} l_\| \propto l_\bot^{2/3},
\end{equation}
where $l_\bot$ and  $l_\|$ are dimensions of an eddy with respect to the local mean magnetic field
(see numerical tests in \citealt{CV00ani, Maron01}; see later developments in
 \citealt{MulG05,Boldy05,Boldy06,GaltiP05,BeresL06,Gogo07,Beres14,Chand15, MallS17}; see also discussions in \citealt{Beres19book,Schek22review, Cho26}).

Weak MHD turbulence, in which $\chi < 1$,    
   also has a long history  of study
(\citealt{Zakha92, GS97, NgB97, Lazarian_1999, Galti00,Nazarenko07,SchekochihinNazarenkoYousef2012}).
Earlier studies reveal that it has a steep energy spectrum and strong anisotropy.
\begin{equation}
  E(k) \propto k^{-2} {\mbox ~~~and~~~}  l_\|  \approx {\mbox constant}.
\end{equation}
Direct numerical simulations of weak MHD turbulence are relatively rare.
This is partially because weak MHD turbulence accepts a rigorous and systematic asymptotic expansion in powers of small nonlinearity
(see \citealt{Galti00}).
A novel aspect of weak MHD turbulence discovered by recent studies is the inverse cascade of kinetic energy
 (\citealt{Alexakis11,SchekochihinNazarenkoYousef2012, Reddy14,Sundar17}; see also \citealt{Bigot11}).
 However, it is not clear under what conditions the inverse cascade occurs.

The Alfv\'en Mach number  
\begin{equation}
M_{A,3D} \equiv v_{3D}/V_A \approx b_{3D}/B_0\approx b/B_0,
\end{equation}
where $v_{3D}$ and $b_{3D}$ are the rms values of the ordinary three-dimensional (3D) velocity and magnetic field components\footnote{
       If there is no inverse cascade, $v= v_{3D} \approx b_{3D} /\sqrt{4 \pi \rho} = b/\sqrt{4 \pi \rho}$.
       If there is inverse cascade, $v > v_{3D} \approx b_{3D}/\sqrt{4 \pi \rho} \approx b/\sqrt{4 \pi \rho}$ (see Section \ref{sect:result}).
         Here, $v$ and $b$ are `total' rms quantities, and  $v_{3D}$, and $b_{3D}$ are the 3D ones, which
              exclude components arising from inverse cascade.
               In the presence of inverse cascade, the total velocity $v$ includes both  the ordinary 3D component $v_{3D}$ and an additional component resulting from inverse cascade.
       Therefore, $v$ can be larger than $v_{3D}$.
                On the other hand, even in the case of inverse cascade, 3D velocity and magnetic fluctuations remain near equipartition, and therefore, we have $v_{3D} \approx b_{3D}$.
}, respectively, 
is a useful parameter to quantify the strength of the nonlinear interaction in case of isotropic driving. 
When turbulence is driven isotropically, 
 $l_{inj,\|} \sim l_{inj,\bot}$ and therefore the parameter $\chi$ ($= vl_{inj,\|}/V_Al_{inj,\bot}$) evaluated on the driving scale is equal to $M_{A,3D}$.
Therefore, in case of isotropic driving, trans-Alfv\'enic turbulence (i.e., $b/B_0 \sim1$) corresponds to strong MHD turbulence, while  sub-Alfv\'enic one (i.e., $b/B_0  < 1$) weak MHD turbulence. In this paper, we assume isotropic driving.
 
 In recent years, the kinetic–magnetic energy partition in sub-Alfv\'enic turbulence has received considerable attention \citep{Federrath2016,Skali21, Beatt22, Skali23, Laz25, Skali26}. 
 A violation of equipartition in the total energies does not necessarily imply a failure of the usual Alfv\'enic relation within the propagating 3D turbulence. 
 We will show that
 an additional slowly varying or quasi-two-dimensional (quasi-2D) velocity component can raise the total kinetic energy while the finite-$k_\|$ Alfv\'enic velocity and magnetic fluctuations remain close to equipartition. This distinction is also important for magnetic-field measurements. The Davis–Chandrasekhar–Fermi (DCF) method  (\citealt{Davis51,CF53}; see also \citealt{ChoYoo16,Lazarian22}), is based on the Alfv\'enic relation between velocity and magnetic perturbations; therefore the relevant question is not whether the total kinetic and magnetic energies are equal, but whether the measured velocity dispersion contains an additional non-Alfv\'enic large-scale component. 
If we can identity the additional non-Alfv\'enic large-scale component and separate the Alfvénic velocity component from the non-Alfv\'enic contamination, total kinetic/magnetic non-equipartition by itself may not require a modified DCF relation (see the companion theoretical paper, Lazarian \& Cho \citeyear{LazarianCho26}, for details).

We note that earlier numerical studies of weak (or sub-Alfv\'enic) MHD turbulence did not systematically isolate the parallel box size   ($L_{box}$) 
 as a control parameter. 
In this paper, 
we show that finite parallel extent can favor inverse kinetic-energy transfer when $L_{box}$ is sufficiently small compared with $L_{cas}$, provided that the forcing supplies a sufficiently long-parallel-coherence velocity component.
In Section 2, we briefly introduce effects of finite box size and 
provide theoretical expectations for inverse cascade in weak MHD turbulence in a periodic domain.
In Section 3, we explain numerical methods.
In Section 4, we give numerical results.
In Sections 5 and 6, we provide discussion and conclusion, respectively.

\section{Theoretical expectations}
\subsection{Interaction of outer-scale eddies in isotropically-driven weak MHD turbulence}
In a strongly magnetized incompressible medium, 
disturbances propagate along the magnetic field lines, and collisions between counter-traveling wave packets are essential for turbulence cascade (\citealt{Kraich65}). 
Let us consider isotropically-driven weak MHD turbulence.
Following arguments in earlier studies (see, for example, \citealt{GS95}), we can show that the change in energy of an outer-scale eddy during a collision is of order of
\begin{equation}
  \Delta E \sim \frac{dE}{dt} \Delta t \sim \frac{vb^2}{l_{inj}}\frac{l_{inj}}{V_A}\sim\frac{vb^2}{V_A}\sim \frac{b^3}{B_0},
\end{equation}
where $dE/dt$ is the rate of energy change, $l_{inj}$ the driving scale, and $\Delta t$ ($\sim l_{inj}/V_A$) the duration of the collision.
Note that from the MHD equations, we have $dE/dt \sim (db/dt)b \sim vb^2/l_{inj}$ at the outer scale.
The fractional change in energy of the outer-scale eddy becomes
\begin{equation}
  \frac{\Delta E}{E} \sim \frac{b}{B_0},
\end{equation}
which is less than unity in weak turbulence.
Therefore, many collisions are necessary to have $\Delta E \sim E$:
if $\Delta E$ changes randomly due to each collision, we will need 
\begin{equation}
    N_{cas} \sim (B_0/b)^2   \label{eq:Ncas}
 \end{equation}
  collisions.
In order to have $(B_0/b)^2$ collisions, an eddy needs to travel a distance
\begin{equation}
   L_{cas} \equiv l_{inj}  (B_0/b)^2 =l_{inj} M_{A,3D}^{-2}.    \label{eq:cas_inj}
\end{equation}

\subsection{Scope of the paper}   \label{sect:scope}
Our numerical study in this paper is subject to the following conditions.
\begin{itemize}
\item We only consider a cubic numerical domain with triply periodic boundary conditions.
\item We adopt the usual isotropic velocity driving in Fourier space. 
         The Fourier coefficients of the random force are non-zero when the wavenumbers are in the range $k_1 \leq k \leq k_2$.
 Note that if we use this type of isotropic Fourier forcing, the global $k_\|=0$ layer receives a finite fraction of the injected power and that perpendicular components of the velocity modes on the global $k_\|=0$ plane generate quasi-2D motions (see  an illustration in Figure \ref{fig:exp}(e)).

 \end{itemize}

\subsection{Effects of small box size (i.e., $L_{box}\lesssim L_{cas}$)}
 
\begin{figure*}
\centering
\includegraphics[width=0.9\textwidth, trim=0.3cm 1cm 4cm 1cm, clip]{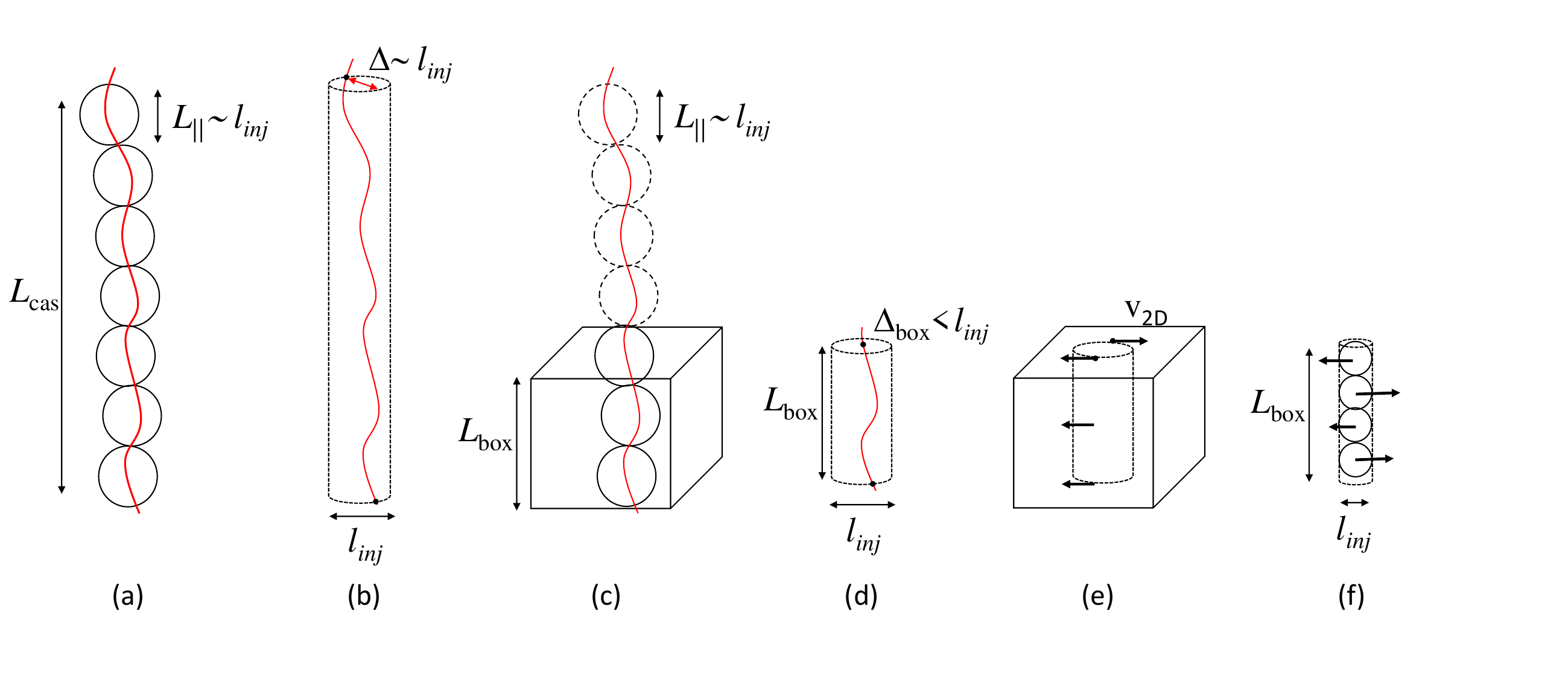}
\caption{ Field-line wandering and quasi-2D motions in weak MHD turbulence. 
The mean-field direction is vertical and  eddies (or wave packets) move along the magnetic field lines.
All eddies drawn in this plot represent driving-scale eddies.
 In weak turbulence, an eddy cascades energy through many collisions with opposite-traveling eddies.
We assume driving is isotropic. Therefore, the parallel and perpendicular sizes, $l_{inj,\|}$ and $l_{inj,\bot}$, respectively, are $\sim l_{inj}$, where $l_{inj}$ is the driving scale. 
(a) We assume $N_{cas}$ collisions are necessary for an outer-scale eddy to complete energy cascade. Note that $L_{cas}=N_{cas}l_{inj}$.
(b) The extent of field-line wandering over the distance of $L_{cas}$ is $\sim l_{inj}$.
(c) 
      When $L_{box} < L_{cas}$, finite-box effects become dynamically important.
(d) If $L_{box}<L_{cas}$, the extent of field-line wandering over the distance of $L_{box}$ is smaller than $l_{inj}$.
(e) Driving in Fourier space results in quasi-two-dimensional (quasi-2D) motions.
    If $L_{box}<L_{cas}$,
    these quasi-2D motions may develop inverse cascade.
(f) Driving in real space may also produce quasi-2D motions.
}
\label{fig:exp}
\end{figure*}

Consider a vertical mean magnetic field and an outer-scale eddy  (or wave packet) moving upward  (see Figure \ref{fig:exp}). 
While moving upward, this eddy will interact with eddies moving downward.
All eddies drawn in Figure \ref{fig:exp}(a) represent outer-scale eddies moving downward. 
We assume driving is isotropic. 
Therefore,   we have  $l_{inj,\|} \sim l_{inj,\bot} \sim l_{inj}$, 
where $l_{inj}$ is the driving scale. 
We also assume turbulence is weak.

In an unbounded weak cascade, an outer-scale perturbation samples many statistically distinct counterpropagating structures over the interaction distance $L_{cas}$ (see Figure \ref{fig:exp}(a)). 
A periodic calculation changes this ordering when $L_{box}<L_{cas}$: the perturbation traverses the parallel domain before the number of statistically independent interactions required for the usual weak cascade has accumulated. 
Periodic recurrence can then influence the slowly varying part of the flow and its coupling to the ordinary 3D cascade. We therefore use $L_{box}<L_{cas}$ as a measure of the importance of finite-box effects, rather than describing the resulting turbulence as a different or “fake” form of weak MHD turbulence. In this subsection, we illustrate finite-box effects.

\subsubsection{A $k^{-5/3}$ energy spectrum}  \label{sect:Kolsp}

A simple finite-box scaling argument suggests that correlated periodic recurrence can produce a $k^{-5/3}$-type perpendicular spectrum over the affected range.
 Suppose that we perform a numerical simulation of weak turbulence using a periodic numerical box whose parallel size $L_{box}$ is
  smaller than $L_{cas}$: $L_{box}<L_{cas}$ (see Figure \ref{fig:exp}(c)).
When we consider an eddy with perpendicular and parallel sizes $l_\bot$ and $l_\|$, respectively, moving upward, it will interact with other eddies of similar size moving downward.
The fractional  change in energy per collision is
\begin{equation}
  \frac{ \Delta E }{ E  } \sim \frac{1}{E}  \frac{dE}{dt} \Delta t 
        \sim \frac{1}{b_l^2} \frac{v_l b_l^2}{l_{\bot}}\frac{l_{\|}}{V_A}
        \sim  \frac{v_l l_\| }{ V_A l_\bot }
                  \sim  \frac{b_l l_\| }{ B_0 l_\bot } .
\end{equation}
There are 
\begin{equation}
   N_{l,box} \sim L_{box}/l_\|
\end{equation}
  eddies along the magnetic field inside the box (imagine a figure similar to Figure \ref{fig:exp}(c), but for a scale smaller than $l_{inj}$).
The fractional change in energy after collisions with these $N_{l,box}$ eddies is 
\begin{equation}
  \left(  \frac{ \Delta E }{E}  \right)_{per~box}
     \sim N_{l,box}^{1/2} \frac{ v_l l_\| }{V_A l_\bot }
      \sim \left( \frac{L_{box}}{l_\|} \right)^{1/2}  \frac{ v_l l_\| }{V_A l_\bot }.    \label{eq:dee}
\end{equation}

Because the domain is periodic, the large-scale pattern encountered after one box crossing is not statistically independent of the pattern encountered before the crossing when the turbulence evolves only weakly during that time. 
Successive interactions can therefore be correlated more strongly than in the idealized unbounded weak-cascade estimate. The following argument should be understood as a finite-box scaling estimate of this enhanced recurrence, not as requiring permanent identity of individual magnetic field lines or eddies. Turbulent reconnection can continually renew detailed magnetic connections while the large-scale periodic velocity pattern remains correlated.

From this observation, we can show that the time required to complete energy cascade is
\begin{eqnarray}
   t_{cas} \sim \frac{L_{box}}{V_A} \left( \frac{  E }{ \Delta E } \right)_{per~box}   \nonumber \\
 \sim    \frac{L_{box}}{V_A}  \left( \frac{l_\|}{L_{box}}\right)^{1/2}  \frac{V_A l_\bot }{ v_l l_\| }, \label{eq:tcas1} \\
      \sim \left( \frac{ L_{box} } { l_{inj} } \right)^{1/2}  \frac{ l_\bot }{ v_l  },     \label{eq:tcas2}
\end{eqnarray}
where we assume $l_\| \approx l_{inj} \approx$ constant.
From constancy of energy cascade rate, we have
\begin{equation}
    \frac{ v_l^2 }{ t_{cas} } \propto \frac{ v_l^3 }{ l_\bot } = \mbox{constant}, 
\end{equation}
which results in a Kolmogorov spectrum:
\begin{equation}
   E(k) \propto k^{-5/3}.
\end{equation}

Transition to usual weak cascade happens when $L_{box}\sim l_{cas}$, where $l_{cas}$ is the parallel interaction length on scale $l$. If $L_{box}\sim l_{cas}$, we will have
\begin{equation}
  \left(  \frac{ \Delta E }{E}  \right)_{per~box}
      \sim \left( \frac{L_{box}}{l_\|} \right)^{1/2}  \frac{ v_l l_\| }{V_A l_\bot } \sim 1.   \label{eq:trans}
\end{equation}
Substituting $v_l \sim v_{3D}(l_\bot/l_{inj,\bot})^{1/3}$ and $l_\| \sim l_{inj,\bot}\sim l_{inj}$, we get
the transition scale:
\begin{equation}
   \frac{ l_\bot }{ l_{inj} } \sim \left( \frac{ v_{3D} }{ V_A } \right)^{3/2}  \left( \frac{ L_{box} }{ l_{inj} } \right)^{3/4}
   = M_{A,3D}^{3/2}  \left( \frac{ L_{box} }{ l_{inj} } \right)^{3/4}.
\end{equation}

\subsubsection{Small field-line wandering: $\Delta_{box} < l_{inj}$}  \label{sect:flw}

The extent of magnetic field-line wandering with respect to the mean field\footnote{
     Unless otherwise stated, field-line wandering in this paper is with respect to the mean magnetic field.
     } 
     in numerical box (i.e.,
over the parallel distance of $L_{box}$)
 is less than $l_{inj}$ if $L_{box} <L_{cas}$, while it is greater than $l_{inj}$ if $L_{box}>L_{cas}$.
Let us first show that field-line wandering over the distance of $L_{cas}$ is  of order $l_{inj}$ in an unbounded domain (see Figure \ref{fig:exp}(b)). 
We note that field-line wandering over a distance of $l_{inj}$ is $\sim (b/B_0) l_{inj}$. 
   When contribution of each eddy is random, field-line wandering over a distance of $L_{cas}$ is 
 \begin{equation}
    \Delta \sim (b/B_0) l_{inj} N_{cas}^{1/2} \sim (b/B_0)(B_0/b) l_{inj}= l_{inj},
\end{equation}
where we use Equation (\ref{eq:Ncas}).

Now, suppose that we perform a numerical simulation of weak turbulence using a periodic numerical box whose parallel size $L_{box}$ is smaller than $L_{cas}$: $L_{box}<L_{cas}$ (see Figure \ref{fig:exp}(c)).
In this case, it is obvious that field-line wandering over the distance of $L_{box}$  is less than $l_{inj}$ (see Figure \ref{fig:exp}(d)).
Of course, we can quantitatively show it  as follows. 
The field-line wandering over a distance of $l_{inj}$ is $\sim (b/B_0) l_{inj}$.
If contribution of each outer-scale eddy is random, the extent of field-line wandering over the distance of $L_{box}$ is 
\begin{eqnarray}
  \Delta_{box} \sim (L_{box}/l_{inj})^{1/2} (b/B_0) l_{inj}  \nonumber  \\
   \sim (L_{box}/l_{inj})^{1/2} (l_{inj}/L_{cas})^{1/2} l_{inj}  \nonumber \\
     = (L_{box}/L_{cas})^{1/2} l_{inj} < l_{inj}.  \label{eq:flbox}
\end{eqnarray}

\subsection{Effects of global $k_\|=0$ velocity driving}

As mentioned in  Section \ref{sect:scope}, our isotropic Fourier forcing for velocity directly injects
energy into  the  global $k_\|=0$ layer and therefore provides a simple estimate of the directly forced long-coherence velocity component (see Figure \ref{fig:exp}(e)).
 When we drive turbulence on the scale $l_{inj}$ in a periodic box of side $L_{box}$,
  the fraction of energy that goes to  the global $k_\| =0 $ modes is $\sim l_{inj}/L_{box}$\footnote{
   For simplicity, let us assume $L_{box}=2\pi$. 
  In this case, the total energy injection rate is proportional to $4\pi k_f^2 \Delta k$ and the energy injection rate for the global $k_\|=0$ plane is proportional to
  $2 \pi k_f \Delta k$, where $k_f$ is the average driving wavenumber and $\Delta k$ is the width of the distribution of the driving wavenumbers.
  Therefore, the fraction of energy that goes to  the global $k_\| =0 $ modes is roughly proportional to $1/k_f$, which becomes $l_{inj}/L_{box}$ in general cases.
 }.
 Therefore, we expect that the magnitude of the zero-frequency-mode velocity (i.e., the global $k_\|=0$ velocity)  on the driving scale is $\sim (l_{inj}/L_{box})^{1/2}$ times the total velocity on the driving scale:
 \begin{equation}
    v_{2D} \sim (l_{inj}/L_{box})^{1/2} v_{3D},  \label{eq:2Dv}
 \end{equation}
 where 
 we do not consider the effect of inverse cascade.
 
 In theory of weak MHD turbulence, it is the local $k_\|=0$ modes, which vary only weakly along a particular local mean magnetic field, that are directly required for forward energy cascade.
 That is, the
global $k_\|=0$ velocity modes are not directly necessary for forward cascade of weak MHD turbulence
(see further discussion in Section \ref{sect:effOfDriv}).

However, if $L_{box} < L_{cas}$, 
 we can show that the global $k_\|=0$ velocity can provide another channel for forward energy cascade of outer-scale eddies.
 Consider an outer-scale vortex tube similar to the one in Figure \ref{fig:exp}(e).
 If we use a periodic numerical domain, this vortex tube is actually infinitely long.
 Now, consider an outer-scale eddy moving inside the tube.
 During one box-crossing time, the fractional change in energy becomes
 \begin{eqnarray}
    \left( \frac{ \Delta E}{ E } \right)_{per~box}  \sim \frac{1}{E} \frac{dE}{dt} \Delta t \sim  \frac{1}{b^2}\frac{v_{2D}b^2}{l_{inj}}\frac{ L_{box} }{V_A} \nonumber \\
    \sim   \left(   \frac{ l_{inj}}{ L_{box}} \right)^{1/2}  \frac{ v_{3D} }{l_{inj}}\frac{ L_{box} }{V_A}  \nonumber \\
    \sim  \left(   \frac{ L_{box}} { l_{inj}}\right)^{1/2}  \frac{ v_{3D} }{V_A},
 \end{eqnarray}
 which is virtually identical to Equation (\ref{eq:dee}) if we evaluate it for an outer-scale eddy (i.e., $l_\| \approx l_\bot \approx l_{inj}$).
 If the outer-scale eddy stays inside the (infinitely long) tube for a sufficiently long time, then the energy cascade time will be identical to Equation  (\ref{eq:tcas2}) evaluated for an outer-scale eddy,
  which means the new cascade channel is as efficient as the cascade considered in Section \ref{sect:Kolsp}.
  
  If the extent of field-line wandering is less than $l_{inj}$, the eddy stays, in effect, inside the tube.
 Since field-line wandering over the distance of $L_{box}$ is $\sim (L_{box}/L_{cas})^{1/2}$ times smaller than $l_{inj}$ (see Equation (\ref{eq:flbox})), the eddy stays inside the tube at least for 
 \begin{equation}
     (\Delta t)_{inside~tube} 
      \sim  \left( \frac{L_{cas}}{L_{box}} \right)^{1/2} \frac{ L_{box} }{ V_A },
\end{equation}
which is identical to Equation (\ref{eq:tcas1}) if we use  $l_\| \approx l_\bot \approx l_{inj}$ for an outer-scale eddy and $v/V_A \sim (l_{inj}/L_{cas})^{1/2}$.
Therefore, the outer-scale eddy stays inside the tube until it completes energy cascade.

Note that we do not take into account inverse cascade so far.
When inverse cascade becomes significant and kinetic energy condenses, the results in this subsection will change.
We do not go into detail here.

\subsection{Condition for inverse cascade}
It is well known that  two-dimensional (2D) hydrodynamic turbulence exhibits an inverse kinetic-energy cascade (see, for example, \citealt{Kraich67,Bof12}). A strong mean magnetic field can 
produce velocity motions with very weak variation along the magnetic field, allowing approximately 2D perpendicular dynamics \citep{Nazarenko07,Alexakis11,SchekochihinNazarenkoYousef2012, Reddy14,Sundar17,Alexakis23}.

For the following reasons, we use $L_{box}/L_{cas}$ as an important finite-box ordering parameter. 
First, the ratio 
$L_{box}/L_{cas}$ provides a simple measure of how strongly the finite parallel extent of the periodic domain affects the weak-cascade dynamics. When $L_{box}\gg L_{cas}$, an outer-scale perturbation can accumulate the statistically independent interactions required for the ordinary weak cascade before periodic recurrence becomes important. When $L_{box}\ll L_{cas}$, the box is sampled repeatedly before the interaction history is completed, and the slowly varying velocity component supplied by the forcing can become dynamically important. We therefore expect inverse kinetic transfer to be favored at sufficiently small $L_{box}/L_{cas}$, provided that the forcing supplies a long-coherence velocity component and that this component survives transfer back into 3D motions.
Second,
magnetic field-line wandering in numerical box can be a measure of the quasi-two-dimensionality.
Large field-line wandering reduces the parallel coherence of the slowly varying velocity structure, which is disfavored for inverse cascade.
Therefore, we expect inverse kinetic transfer to be favored at sufficiently small $L_{box}/L_{cas}$, which guarantees sufficiently small field-line wandering in numerical box\footnote{
       Field-line wandering may also affect dynamics of outer-scale vortex tubes.
      Consider outer-scale vortex tubes similar to the one in Figure \ref{fig:exp}(e).
       We expect inverse cascade in 3D MHD turbulence if the vortex tubes behave in a similar way to 2D outer-scale eddies.
       If field-line wandering in numerical box is larger than $l_{inj}$, 
       outer-scale vortex tubes are magnetically connected, and hence their behavior may be different 
       from that of 2D outer-scale eddies.
       However, since turbulent reconnection continually renews detailed
       connectivity,  this argument requires further clarifications.
}.
We will discuss further details in the companion theoretical paper (Lazarian \& Cho \citeyear{LazarianCho26}).

We therefore use 
\begin{equation}
   L_{box}/L_{cas} < C,    \label{eq:condi3}
\end{equation}
as an empirical finite-box ordering for the onset of inverse transfer, where \(C\) is expected to be of order unity but needs not be universal. 
For isotropic driving, 
\begin{equation}
   L_{box}/L_{cas} \sim M_{A,3D}^{2} (L_{box}/l_{inj}) < C. \label{eq:condi2}
\end{equation}
This ordering is not by itself a sufficient condition for inverse transfer. The forcing must also supply a velocity component with sufficiently long parallel coherence, and this component must survive coupling to the 3D turbulent motions. The simulations below separately test these two ingredients: Sections \ref{sect:41}–\ref{sect:43} examine the finite-box ordering, while Section \ref{sect:effOfDriv} examines the role of direct forcing of the global \(k_\parallel=0\) component.

When kinetic energy reaches the largest scale of the system (i.e., $k=1$), energy will condense there.
We will discuss detailed physics of velocity condensate and its saturation in the companion paper (Lazarian \& Cho \citeyear{LazarianCho26}).

\begin{deluxetable*}{lcccccccc}
\tabletypesize{\scriptsize}
\tablecaption{Parameters of Simulations}
\tablewidth{0pt}
\tablehead{ 
\colhead{Run} & 
\colhead{Resolution} &
\colhead{$k_f$\tablenotemark{a}} &
\colhead{$B_0$\tablenotemark{b}} &
\colhead{$<v^2>$\tablenotemark{c}} & 
\colhead{$<b^2>$\tablenotemark{d}} &
\colhead{$M_{A,3D}$\tablenotemark{e} } & 
\colhead{$L_{box}/L_{cas}$\tablenotemark{f} }  &
\colhead{Note } 
 } 
\startdata
IK1R1        &  $256^3$  &  1.4  & 1 & 0.450    & 0.0483            &  0.220  &  0.0681   &   incompressible \\
Ik1R2         &  $256^3$  &  1.4  & 1 & 0.592    & 0.0939           &  0.306  &  0.132    &   incompressible \\
IK1R3         &  $256^3$  &  1.4  & 1 &  0.723   &  0.190            & 0.435  &  0.267   &   incompressible   \\
IK1R4         &  $256^3$  &  1.4  & 1 &  0.869   &  0.311         &  0.558  &  0.438    &   incompressible \\
IK1R5         &  $256^3$  &  1.4  & 1 &  0.923   &   0.391          &  0.625 &  0.551   &   incompressible \\
\hline
IK3R1        &  $256^3$  &  3.3  & 1 & 0.326    & 0.0123            &  0.111  &  0.0409  &  incompressible  \\
Ik3R2         &  $256^3$  &  3.3  & 1 & 0.345    & 0.0555           &  0.236  &  0.184  &   incompressible \\
IK3R3         &  $256^3$  &  3.3  & 1 &  0.346   &  0.108            & 0.329  &  0.359    &   incompressible  \\
IK3R4         &  $256^3$  &  3.3  & 1 &  0.301   &  0.156         &  0.395 &  0.518   &   incompressible \\
IK3R5         &  $256^3$  &  3.3  & 1 &  0.316   &   0.188          &  0.433 &  0.623   &   incompressible  \\
\hline
IK10R1        &  $256^3$  &  10.1  & 1 & 0.310        &  0.0114  &  0.107  & 0.116   &   incompressible \\
Ik10R2         &  $256^3$  &  10.1  & 1 & 0.279        &  0.0178  &  0.133 & 0.180  &   incompressible \\
IK10R3         &  $256^3$  &  10.1  & 1 &  0.236      & 0.0246  &  0.157 & 0.248   &   incompressible \\
IK10R4         &  $256^3$  &  10.1  & 1 &  0.0450      &  0.0295 &  0.172 & 0.298  &   incompressible  \\ 
IK10R5         &  $256^3$  &  10.1  & 1 &  0.0617      &  0.0501 &  0.224  & 0.506   &   incompressible \\
\hline
\hline
CK3R1        &  $256^3$  &  3.3  & 4  &   3.54    & 0.295            &  0.136  &  0.0612    &   compressible \\
Ck3R2         &  $256^3$  &  3.3  & 3  &   2.61    & 0.338           &  0.194  &  0.125    &  compressible  \\
CK3R3         &  $256^3$  &  3.3  & 2  &  1.32    &  0.408            & 0.319  &  0.339     &   compressible   \\
CK3R4         &  $256^3$  &  3.3  & 1.5 &  0.945   &  0.503        &  0.473 &  0.742      &   compressible   \\
CK3R5         &  $256^3$  &  3.3  & 1  &  0.828   &   0.691          &  0.831 &  2.30     &   compressible    \\
\hline
\hline
REF1         &  $256^3$  &  3.3  & 1  &  0.0814   &   0.800          &  0.283 &  0.264     &   incompressible; no driving for $k_\|=0$    \\
\enddata
\tablecomments{
\tablenotetext{a}{Median driving wavenumber.} 
\tablenotetext{b}{The strength of the mean magnetic field, which is the same as the Alfv\'en speed of it in numerical units.} 
\tablenotetext{c}{$v^2$ after saturation.} 
\tablenotetext{d}{$b^2$ after saturation. }
\tablenotetext{e}{The average Alfv\'enic Mach number ($M_{A,3D} \equiv  v_{3D}/V_A$) after saturation. 
      Since $v_{3D}\approx b_{3D}\approx b$, we calculate $M_{A,3D}$ from $b/B_0$.} 
\tablenotetext{f}{ $L_{box}$ is the size of the computational box. $L_{cas}$ is the distance for an eddy to travel to complete cascade.
     $L_{cas}=(B_0/b)^2 l_{inj}$ in case of isotropic driving.} 
    }
\label{tbl:sim}
\end{deluxetable*}
 
\section{Numerical Methods} \label{sect:num}

We mainly use a pseudospectral code to solve the 
incompressible MHD equations in a periodic box of size $2\pi$:
\begin{equation}
\frac{\partial {\bf v} }{\partial t} = -(\nabla \times {\bf v}) \times {\bf v}
      +(\nabla \times {\bf B})
        \times {\bf B} + \nu \nabla^{2} {\bf v} + {\bf f} + \nabla P' ,
        \label{veq}
\end{equation}
\begin{equation}
\frac{\partial {\bf B}}{\partial t}= 
     \nabla \times ({\bf v} \times{\bf B}) + \eta \nabla^{2} {\bf B} ,
     \label{beq}
\end{equation}
\begin{equation}
      \nabla \cdot {\bf v} =\nabla \cdot {\bf B}= 0,
\end{equation}
where $\bf{f}$ is random driving force,
$P'\equiv P + {\bf v}\cdot {\bf v}/2$, ${\bf v}$ is the velocity,
and ${\bf B}$ is magnetic field divided by $(4\pi \rho)^{1/2}$.
Other variables have their usual meaning.
The strength  of the mean magnetic field 
(i.e., Alfv\'en speed $V_A$ in numerical units)
is set to unity: $B_0=1$ in incompressible runs.
Therefore, the wave crossing time of the system is $2\pi$: $L_{box}/V_A=2\pi/1=2\pi$.
We use  $256^3$ collocation points (see Table 1).
At $t=0$, the magnetic field has only the uniform component and the velocity is zero.

We drive turbulence on three different scales: 
\begin{itemize}
\item Runs with $k_f\sim 1.4$ (IK1R$\ast$): We use 16 forcing components with $1\leq k_f \leq 2$.
   The median driving wavenumber is $\approx 1.4 $.
\item Runs with $k_f\sim 3.3$ (IK3R$\ast$): We use 88 forcing components with $2.5\leq k_f \leq 4.0$.
   The median driving wavenumber is $\approx 3.3 $.
\item Runs with $k_f\sim 10.1$ (IK10R$\ast$): We use $\sim 2000$ forcing components with $8.5 \leq k_f \leq 11.5$.
   The median driving wavenumber is $\approx 10.1 $.
\end{itemize}
Each forcing component has correlation time of $\sim 1$.
We change $M_{A,3D}$ by changing the energy-injection rate. 

To see the effect of compressibility, we also perform compressible MHD simulations (see \citealt{ChoL02prl, ChoL03mnras} for details of the code)\footnote{
 The turbulence
driving force (\textbf{f}) can have solenoidal ($\nabla \cdot \textbf{f}=0$) and
compressive ($\nabla \times \textbf{f} =0$) components. 
In this study, we use purely solenoidal driving.
Earlier studies have shown that the
driving modes might play a role for compressible results (see \citealt{Federrath10}).
Therefore, the effect of compressive driving warrants further investigation.
}.
Runs CK$\ast$ in Table 1 are compressible runs, while  Runs IK$\ast$  are incompressible ones.
Simulation setups for the compressible runs are very similar to those for the incompressible ones with $k_f\sim 3.3$.
However, we control $M_{A,3D}$ by changing the strength of the mean magnetic field $B_0$ in compressible simulations.
The sonic Mach number is $\sim 1$ for CK3R5 and CK3R4, and larger than unity for CK3R1, CK3R2 and CK3R3.
In our simulations, the sound speed $c_s$ is fixed and set to unity.
Therefore, the sonic Mach number is equal to $v$: $M_s\equiv v/c_s =v$.

In incompressible simulations, $\nu=\eta$ and
hyperviscosity and hyperdiffusion are used for dissipation terms.
The power of hyperviscosity
is set to 3, such that the dissipation term in the above equation
is replaced with
\begin{equation}
 -\nu_n (\nabla^2)^n {\bf v},
\end{equation}
where $n=3$.
The same expression is used for the magnetic dissipation term.
In compressible simulations, we rely on numerical viscosity.

\begin{figure*}
\centering
\includegraphics[width=1.0\textwidth, trim=1cm 14cm 1cm 5cm, clip]{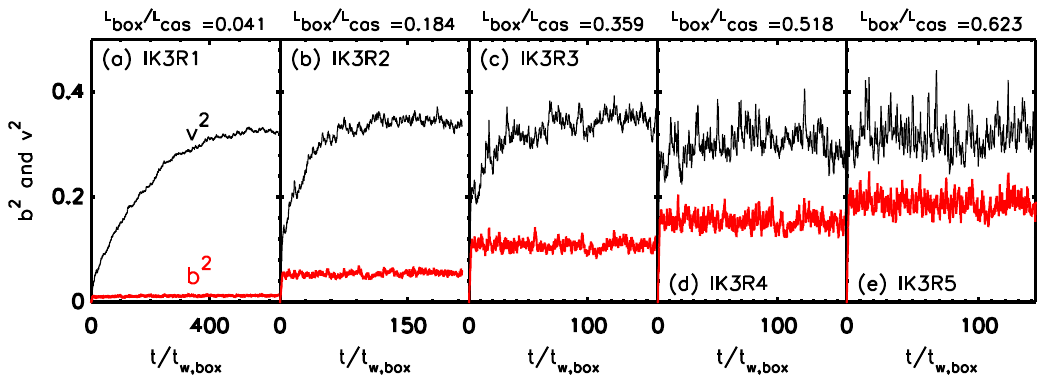}
\caption{Time evolution of $v^2$ (black curves) and $b^2$ (red curves) in
  incompressible runs with $k_f \sim 3.3$. Here $k_f$ is the driving wave number.
  The ratio $L_{box}/L_{cas}$ 
  increases from left to right.
   When  $L_{box}/L_{cas} \gtrsim 0.4$,  there is a rough equipartition between $v^2$ and $b^2$ (see panels (d) and (e)).
    However, when  $L_{box}/L_{cas} \lesssim 0.4$,  $v^2$ is clearly larger than $b^2$ (see panels (a)-(c)).
    In all panels, $M_{A,3D}^2$ is about $k_f$ ($\sim 3.3$) times smaller than $L_{box}/L_{cas}$ (see Table 1)
    and the box-crossing time of the wave ($t_{w,box}\equiv L_{box}/V_A$) is equal to $2 \pi$.
   }
\label{fig:time}
\end{figure*}

\begin{figure*}
\centering
\includegraphics[width=1.0\textwidth, trim=1cm 12.5cm 1cm 2cm, clip]{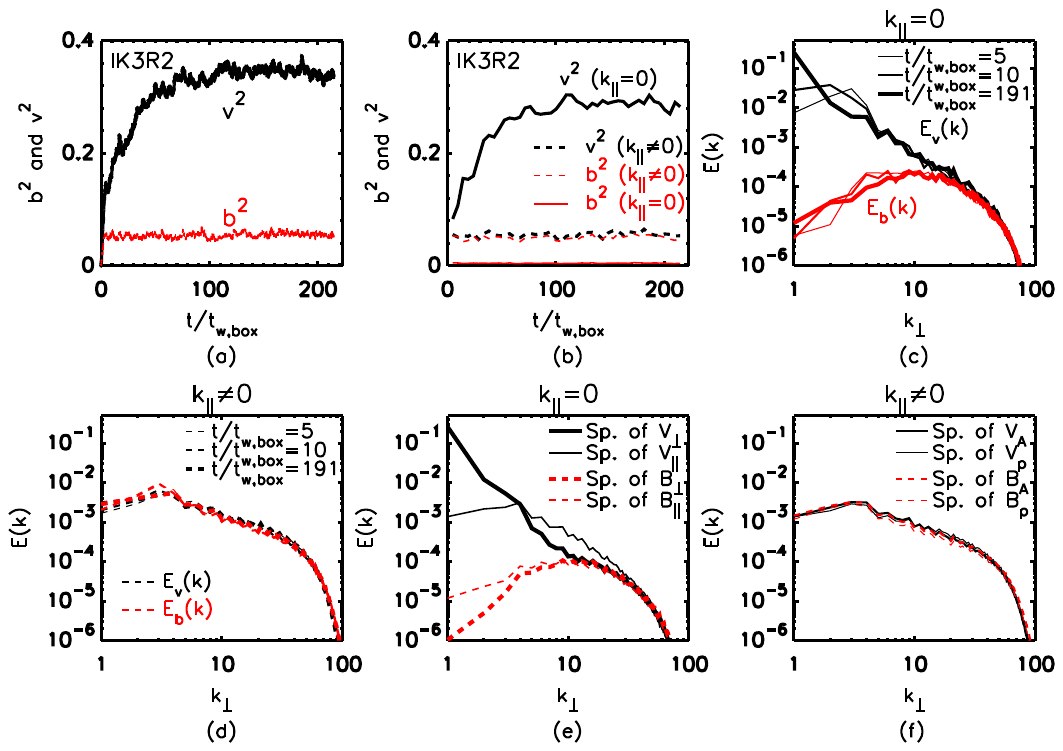}
\caption{Evidence for inverse transfer of kinetic energy on the global $k_\|=0$ plane. From Run IK3R2.
(a) Same as Fig. \ref{fig:time}(b).
(b) Kinetic energy ($v^2$) on the global $k_\|=0$ plane is responsible for the  growth of $v^2$ in the left  panel.
 (c) Velocity on the global $k_\|=0$ plane (i.e., zero-frequency-mode velocity) shows inverse cascade.  Magnetic field on the same plane does not show inverse cascade.
 (d) Velocity and magnetic fields with $k_\|\neq0$ do not show inverse cascade.
 (e) Perpendicular velocity  on the $k_\|=0$ plane shows inverse cascade, while parallel one does not.
 (f) There is very good energy equipartition between Alfv\'en and pseudo-Alfv\'en modes with $k_\| \neq 0$.
   }
\label{fig:inv}
\end{figure*}

\begin{figure*}
\centering
\includegraphics[width=1.0\textwidth, trim=0cm 0cm 0cm 0cm, clip]{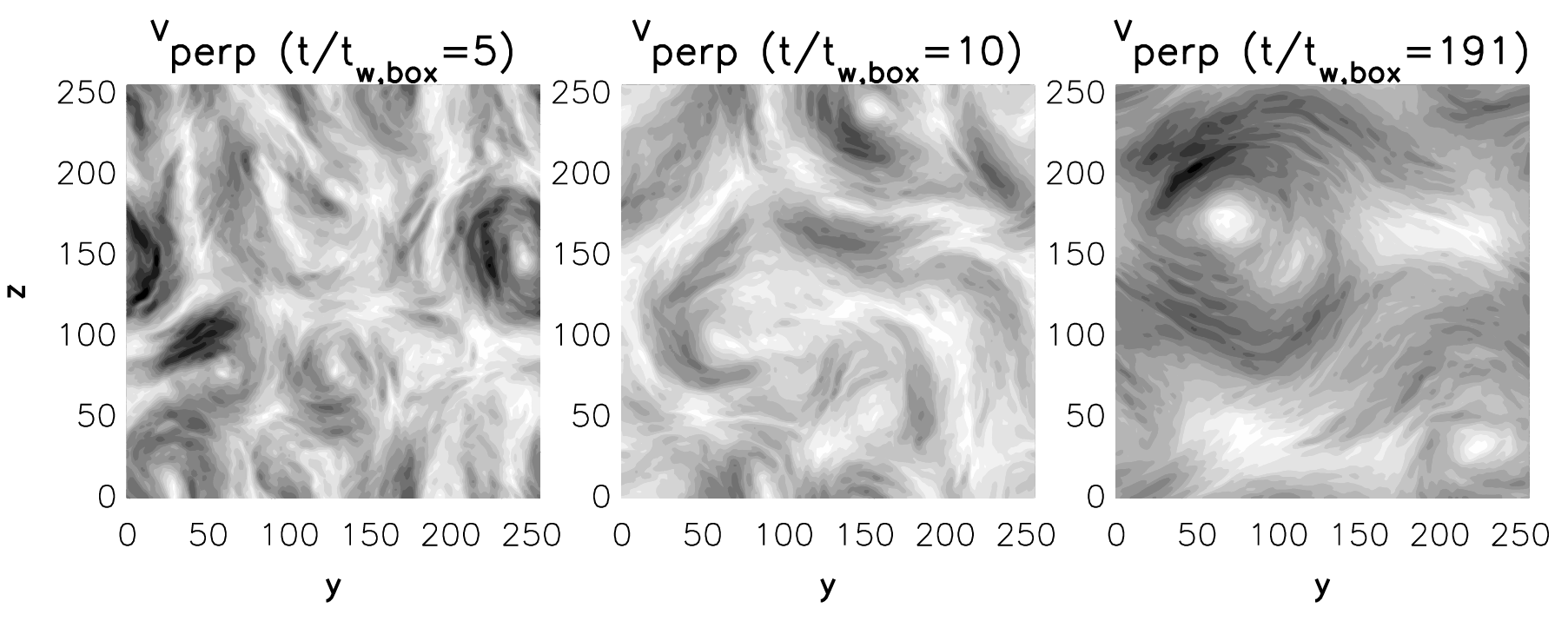}
\caption{
Contour plots of the magnitude of perpendicular velocity on the global $k_\|=0$ plane.
From left to right, time increases: $t/t_{w,box} \approx $ 5, 10, and 191, where $t_{w,box}$ is the box-crossing time of the Alfv\'en wave.
Characteristic length scale increases as time goes on, which demonstrates inverse cascade of kinetic energy.  From Run IK3R2.
The mean magnetic field \textbf{B}$_0$ is along the $x$-direction.
   }
\label{fig:conto}
\end{figure*}

\section{Results}   \label{sect:result}
In this section, we present results from incompressible runs. 
In the next section, we briefly discuss the effects of compressibility.

\subsection{Results for $k_f\sim 3.3$}   \label{sect:41}
Figure \ref{fig:time} shows time evolution of $v^2$ and $b^2$ for incompressible runs with $k_f\sim 3.3$.
From left to right, the value of $L_{box}/L_{cas}$ increases.
We can clearly observe violation of energy equipartition in the left three panels, where $L_{box}/L_{cas}  \lesssim 0.36$. 
The three panels show that $b^2$ reaches saturation earlier than $v^2$ and that $v^2 > b^2$ after saturation.
They also show that the smaller the Alfv\'en Mach number ($M_{A,3D}\approx b/B_0$; note that $M_{A,3D}^2 \sim (L_{box}/L_{cas})/k_f$) is, the larger the saturation time is.
On the contrary, we see rough energy equipartition  in two rightmost panels, where
$L_{box}/L_{cas} \gtrsim 0.52$. 
Both $v^2$ and $b^2$ reach saturation early in the panels.

 In Figure \ref{fig:inv}, we plot more results for Run IK3R2. 
Figure \ref{fig:inv}(a), which is virtually identical to Figure \ref{fig:time}(b), shows that 
$v^2$ grows until $t/t_{w,box}\lesssim 100$ and saturates after $t/t_{w,box}\sim 100$,
where $t_{w,box}$ ($\equiv L_{box}/V_A$) is the box-crossing time of the wave.
Figure \ref{fig:inv}(b) clarifies that the growth of $v^2$ before $t/t_{w,box}\sim 100$ in IK3R2 is mainly due to 
$v^2$ on the global $k_\|=0$ plane (see the black solid curve), which is consistent with the picture of quasi-2D inverse cascade.
The value of $b^2$ on the  global  $k_\|=0$ plane is very small (see the red solid curve). 
Both $v^2$ and $b^2$ have similar values for $k_\|\neq 0$, which means that
there is energy equipartition for the finite-$k_\|$ modes (i.e., modes with $k_\|\neq 0$; see dashed curves).
Since the finite-$k_\|$ velocity and magnetic fluctuations are virtually 3D velocity and magnetic fluctuations, the results in Figure \ref{fig:inv}(b) imply that $v>v_{3D} \approx b_{3D} \approx b$ in IK3R2.
Here, $v$ and $b$ are the `total' rms quantities and $v_{3D}$ and $b_{3D}$ are the ones for 3D components, which exclude components arising from inverse cascade.

Figure \ref{fig:inv}(c) shows energy spectra of the global $k_\|=0$ velocity (black curves) and the global $k_\|=0$ magnetic field (red curves)
for three time points: $t/t_{w,box}\approx 5$ (before the main growth of $v^2$), $10$ (during the main growth  of $v^2$) and $191$ (after saturation of $v^2$) in IK3R2.
The velocity spectrum at $t/t_{w,box} \approx 5$ peaks at $k=3$, which is the driving wavenumber.
We observe that the peak of the velocity spectrum gradually moves to larger scales (i.e., to smaller wavenumbers), which indicates that inverse cascade of kinetic energy happens on the global $k_\|=0$ plane.
On the other hand, magnetic spectra do not show such inverse cascade.
Figure \ref{fig:inv}(d) demonstrates that non-zero-frequency-mode
velocity and magnetic field
(i.e., those with $k_\|\neq 0$)
do not show inverse cascade and that they remain close to equipartition.

In Figure \ref{fig:inv}(e), we plot spectra of parallel and perpendicular components of the global $k_\|=0$ velocity (black curves) and magnetic field (red curves) after saturation of $v^2$ in  IK3R2.
Velocity perpendicular to the mean magnetic field dominates and exhibits inverse cascade (see the thick black solid curve).
This result confirms that it is the perpendicular velocity on the global $k_\|=0$ plane that forms 2D vortex tubes and exhibits inverse cascade (see the cartoon in Figure \ref{fig:exp}(e)).
In Figure \ref{fig:inv}(f), we plot energy spectra of  non-zero-frequency  Alfv\'en and pseudo-Alfv\'en\footnote{
        Pseudo-Alfv\'en modes are slow MHD waves in the incompressible limit. 
       They have polarization perpendicular to $\mathbf{k}$ and also to  that of Alfv\'en wave with the same 
       $\mathbf{k}$, where $\mathbf{k}$ is the wave vector.
}  modes in IK3R2.
In the panel, all spectra virtually coincide, which means that they satisfy energy equipartition.

The mode separation in Figure \ref{fig:inv} is important for interpreting the total kinetic-to-magnetic energy ratio. The growing kinetic excess resides predominantly in the perpendicular velocity on the global \(k_\parallel=0\) plane. By contrast, the finite-\(k_\parallel\) Alfvén and pseudo-Alfvén components remain close to kinetic--magnetic equipartition. Therefore, the inequality \(v^2>b^2\) does not represent a breakdown of Alfvénic equipartition in the ordinary 3D turbulent component. Instead, the simulations show coexistence of an approximately Alfvénic 3D cascade and an additional predominantly kinetic, long-parallel-coherence component that undergoes inverse transfer.
We use global \(k_\parallel=0\) here as a directly measurable numerical diagnostic. It should not be identified exactly with a locally defined quasi-2D component, because the dynamically relevant parallel direction follows the local magnetic field. A local-field mode decomposition would be required to establish that correspondence quantitatively.

We visualize inverse cascade in Figure \ref{fig:conto}.
Each panel displays the magnitude of perpendicular velocity projected along the line of sight parallel to the mean magnetic field.
Note that we can also obtain the projected velocity from the perpendicular  velocity components on the global $k_\|=0$ plane (see, for example, \citealt{ChoL02cmb}).
From left to right, time increases: $t/t_{w,box} \approx 5$, $10$, and $191$.
We observe that the size of typical structures increases as inverse cascade proceeds.

\begin{figure*}
\centering
\includegraphics[width=1.0\textwidth, trim=1cm 12cm 1cm 1cm, clip]{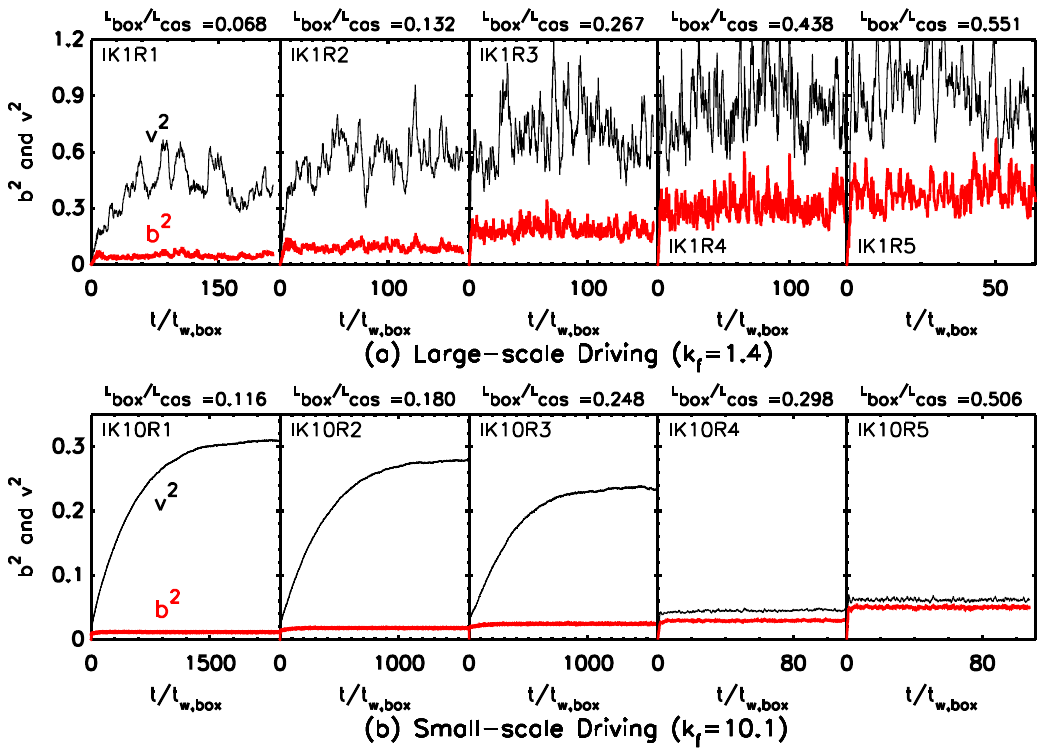}
\caption{Time evolution of $v^2$ (black curves) and $b^2$ (red curves) in
 incompressible runs with $k_f\sim 1.4$ (upper panels) and $k_f \sim 10.1$ (lower panels). 
  The ratio $L_{box}/L_{cas}$ and hence $M_{A,3D}^2 k_f$ increase from left to right.
  When  $L_{box}/L_{cas}$ is large there is a rough equipartition between $v^2$ and $b^2$ (see right panels).
    On the other hand, when  $L_{box}/L_{cas}$ is small,  $v^2$ is clearly larger than $b^2$ (see left panels).
    (a) $k_f\sim 1.4$. 
    (b) $k_f\sim 10.1$. 
      }
\label{fig:kf10}
\end{figure*}

\subsection{Effects of the driving scale}  \label{sect:42}

Figure \ref{fig:kf10} displays time evolution of $v^2$ and $b^2$ for runs with $k_f \sim 1.4$ (upper panels) and $k_f\sim 10.1$ (lower panels).
From left to right, the value of $L_{box}/L_{cas}$ increases.
In general, the results for $k_f\sim 1.4$ and $k_f\sim 10.1$ are similar to those for $k_f\sim 3.3$: we observe violation of equipartition, and hence existence of inverse cascade, when $L_{box}/L_{cas}$ is small (see left panels), while
we observe a rough energy equipartition, and hence no inverse cascade, when $L_{box}/L_{cas}$ is large (see right panels).
We observe this trend more clearly when $k_f$ is large.
In upper panels ($k_f\sim 1.4$), both $v^2$ and $b^2$ gradually decrease as we move from right to left.
Therefore, it is difficult to see the effect of inverse cascade clearly.
This is because $k_f$ is small, and hence the driving scale is very close to the size of the numerical domain.
On the other hand, $v^2$ suddenly increases, while $b^2$ gradually decreases, as we move from right to left in lower panels  ($k_f\sim 10$).
Therefore, when $k_f\sim 10$, we observe  an
abrupt change from equipartition to non-equipartition as $L_{box}/L_{cas}$ decreases,
which implies clear transition from usual 3D forward cascade to quasi-2D inverse cascade.
The results for $k_f \sim10$ also show that saturation time for inverse cascade is large when  the Alfv\'en Mach number $M_{A,3D}$ is small.
When there is no inverse cascade, both $v^2$ and $b^2$ reach saturation early.

\begin{figure*}
\centering
\includegraphics[width=1.0\textwidth, trim=1cm 19.5cm 1cm 1cm, clip]{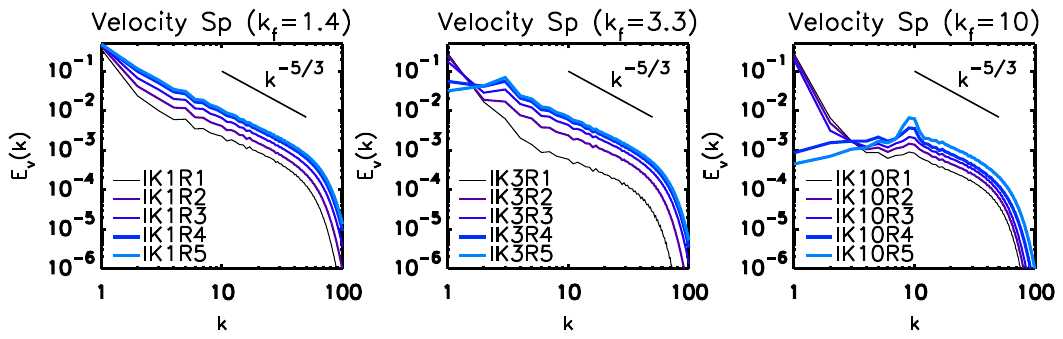}
\caption{ Average energy spectra of `total' velocity.
Average is taken after saturation of $v^2$.
    (Left) Runs with $k_f\sim 1.4$.
        (Middle) Runs with $k_f\sim 3.3$.
    (Right) Runs with $k_f\sim 10.1$.
      }
\label{fig:vtotsp}
\end{figure*}

\subsection{Transition to inverse cascade}   \label{sect:43}
In our simplified model, the ratio $L_{box}/L_{cas}$ is important.
When $L_{box}/L_{cas}$ is large, we will have usual 3D forward cascade and energy equipartition. When it is small, we will have inverse cascade and violation of energy equipartition.
Suppose that we gradually decrease $L_{box}/L_{cas}$  from a large value.
Then, when does transition from forward cascade to inverse cascade happen?
It is likely that transition happens gradually as we decrease $L_{box}/L_{cas}$.
In this subsection, we  estimate the transition range for our simulations.

In principle, we can find the transition interval from Figure \ref{fig:time} and Figure \ref{fig:kf10}.
But, a better way is to look at energy spectrum of velocity (see Figure \ref{fig:vtotsp}).
From the figure, we can estimate the transition interval as follows.
\begin{itemize}
\item For $k_f\sim 1.4$: Spectra for IK1R1, IK1R2, and IK1R3 deviate from a single power law: they get steeper as we move from $k\sim 3$ to $k=1$, which implies velocity condensation at $k=1$.
   Therefore, we conclude that they exhibit  inverse cascade. Spectra for IK1R4 and IK1R5 do not imply inverse cascade. 
   Therefore, the transition
   interval lies between $L_{box}/L_{cas}\sim 0.267$ and $\sim 0.438$ (see Figure \ref{fig:kf10}(a) or Table 1).

\item For $k_f\sim 3.3$: Spectra for IK3R1, IK3R2, and IK3R3  have very sharp maxima at $k=1$.
   Therefore, we conclude that they exhibit  inverse cascade. 
   Spectrum for IK3R4 shows a weak inverse cascade, which means it is in the transition interval.
     Spectrum for IK3R5 has a clear peak at the driving wavenumber (i.e., $k\approx3$), which implies there is no (or negligible, if any) inverse cascade.
  Therefore, the transition
   interval lies between $L_{box}/L_{cas}\sim 0.359$ and $\sim 0.623$ (see Figure \ref{fig:time}(c) \& (e) or Table 1).

\item For $k_f\sim 10.1$: 
  Spectra for IK10R1, IK10R2, and IK10R3  have very sharp maxima at $k=1$.
   Therefore, we conclude that they exhibit  inverse cascade. 
   Spectrum for IK10R4 shows a weak inverse cascade, which means it is in the transition interval.
        Spectrum for IK10R5 implies there is no (or negligible, if any) inverse cascade.
     Therefore, the transition
   interval lies between $L_{box}/L_{cas}\sim 0.248$ and $\sim 0.506$
    (see Figure \ref{fig:kf10}(b) or Table 1).

\end{itemize}

The three estimates give transition intervals \(0.267\lesssim L_{\rm box}/L_{\rm cas}\lesssim0.438\), \(0.359\lesssim L_{\rm box}/L_{\rm cas}\lesssim0.623\), and \(0.248\lesssim L_{\rm box}/L_{\rm cas}\lesssim0.506\) for \(k_f\sim1.4\), 3.3, and 10.1, respectively. 
These intervals overlap substantially, particularly around \(L_{\rm box}/L_{\rm cas}\sim0.4\).
 The present simulations are therefore consistent with an order-unity transition controlled primarily by \(L_{\rm box}/L_{\rm cas}\), but the spacing of the runs is not sufficient to determine a unique critical value or to establish its universality. Dependence on the forcing geometry is examined separately in Section 5.5.

\section{Discussion}  \label{sect:discuss}

\subsection{Effects of compressibility}
\begin{figure*}
\centering
\includegraphics[width=1.0\textwidth, trim=1.4cm 14cm 1.4cm 7cm, clip]{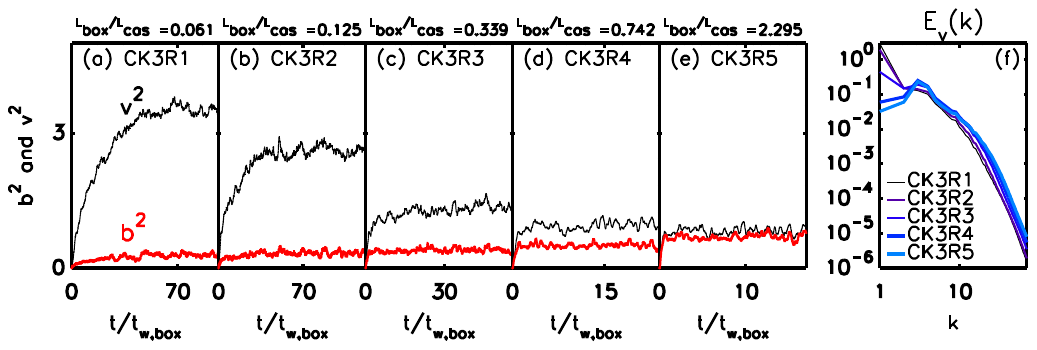}
\caption{Time evolution of $v^2$ (black curves) and $b^2$ (red curves) and spectra of total velocity
 for compressible runs with $k_f \sim 3.3$. 
 (a)$\sim$(e)
  In compressible runs, we change $M_{A,3D}$ by varying $B_0$: $B_0$ decreases from left to right: $B_0$=4, 3, 2, 1.5, and 1, respectively.
  The ratio $L_{box}/L_{cas}$ and hence $M_{A,3D}^2 k_f$, increases from left to right.
   When  $L_{box}/L_{cas} \gtrsim 0.7$,  there is a rough equipartition between $v^2$ and $b^2$ (see panels (d) and (e)).
    On the contrary, when  $L_{box}/L_{cas} \lesssim 0.34$,  $v^2$ is larger than $b^2$ (see panels (a)-(c)).
    (f) Average spectra of total velocity. Average is taken after saturation of $v^2$.
   }
\label{fig:comp}
\end{figure*}

Our incompressible simulations show that inverse kinetic transfer and a large kinetic excess occur when $L_{box}/L_{cas}$ is sufficiently small for the forcing and geometry considered here. 
Compressibility can modify this behavior. 
Recent 2D calculations find relatively small effects for $M_s\lesssim1$ and much stronger effects in highly supersonic turbulence  \citep{Fouxon_2023}. Our 3D compressible sequence with $M_s\sim 1$ shows the same qualitative finite-box trend as the incompressible runs: CK3R1–CK3R3 exhibit inverse transfer at small $L_{box}/L_{cas}$, whereas CK3R4 and CK3R5 do not (see Figure \ref{fig:comp}).

These calculations support the narrower conclusion that modest, approximately transonic compressibility does not qualitatively remove the inverse-transfer phenomenon in the parameter range studied here. They do not establish the behavior of strongly supersonic weak MHD turbulence. Large density contrasts, shocks, and compressive driving can introduce additional dynamics (see, for example, \citealt{Federrath2016,Beattie25}), so the highly supersonic regime should be regarded as an open problem rather than extrapolated from the present sequence.

 \subsection{Timescale for inverse cascade}
We note that inverse cascade is a very slow process. 
Figure \ref{fig:time} shows that inverse cascade saturates after 
$t/t_{w,box} \sim 500, 100, 50$
 in runs with $L_{box}/L_{cas} \sim 0.041$, $0.184$, and $0.359$, respectively.
Let us compare the saturation time and the 2D eddy turnover time.
At the moment of saturation of magnetic energy (i.e., before onset of  main inverse cascade), we expect $v_{2D}^2 \sim v_{3D}^2(l_{inj}/L_{box} )\sim b^2(l_{inj}/L_{box})$.
Therefore, the 2D eddy turnover time is
\begin{equation}
  \frac{l_{inj}}{v_{2D}} \sim \frac{l_{inj}}{ b (l_{inj}/L_{box})^{1/2} } = \frac{ L_{box}/B_0 }{ b/B_0 }\left( \frac{l_{inj}}{L_{box}} \right)^{1/2}.
\end{equation}
Since $b/B_0 \sim (l_{inj}/L_{cas})^{1/2}$ and $L_{box}/B_0 = 2\pi$ in our incompressible simulations, we obtain 
\begin{equation}
  \frac{l_{inj}}{v_{2D}} \bigg/ \frac{L_{box}}{B_0}   \sim    \left( \frac{L_{cas}}{L_{box}} \right)^{1/2}.
\end{equation}
The resulting 2D eddy turnover times 
normalized by the box-crossing time (=$L_{box}/B_0$)
are $\sim$4.9,  $\sim$2.3, and $\sim$1.7 for Runs IK3R1, IK3R2, and IK3R3, respectively.
Therefore, the saturation time is much larger than the 2D eddy turnover time.
We can draw a similar conclusion for Figure \ref{fig:kf10}.

\subsection{Effects of anisotropic driving}

In this paper, we assume isotropy of driving.
For anisotropic driving, the comparison of $L_{box}$ with the appropriate interaction length $L_{cas}$ remains relevant, but it is not by itself a sufficient condition for inverse transfer because the population of long-parallel-coherence velocity motions depends on the forcing geometry.

In case of anisotropic driving, the expression for $L_{cas}$ changes since $l_{inj,\bot} \neq l_{inj, \|}$:
\begin{equation}
   L_{cas} \sim (B_0 l_{inj,\bot}/b l_{inj,\|})^2 l_{inj,\|},
\end{equation}
where $l_{inj,\bot}$ and $l_{inj,\|}$ are driving scales in perpendicular and parallel directions, respectively.
The condition for weak turbulence also changes:
\begin{equation}
   bl_{inj,\|}  / B_0 l_{inj,\bot} < 1.
\end{equation}

 \begin{figure}
\centering
\includegraphics[width=0.45\textwidth, trim=2cm 12cm 1.4cm 2cm, clip]{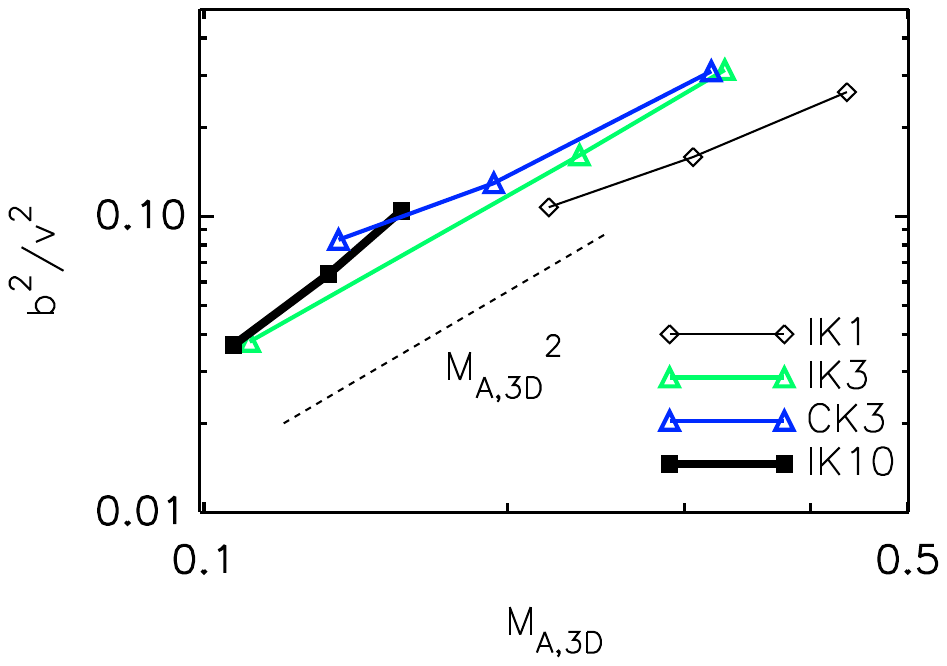}
\caption{Dependence of $b^2/v^2$ on $M_{A,3D}$ in runs with inverse cascade.
  Runs with $k_f \sim 3.3$ (green and blue lines) and $k_f\sim 10.1$ (thick black line) roughly follow the empirical relation $b^2/v^2 \propto M_{A,3D}^2$.
  However, runs  with $k_f\sim 1.4$ (thin black line) follow  a shallower scaling relation.
  From Runs IK1R1 through IK1R3, IK3R1 through IK3R3, IK10R1 through IK10R3, and CK3R1 through CK3R3.
   }
\label{fig:summary}
\end{figure}
 \begin{figure*}
\centering
\includegraphics[width=1.0\textwidth, trim=1cm 19.5cm 1cm 2cm, clip]{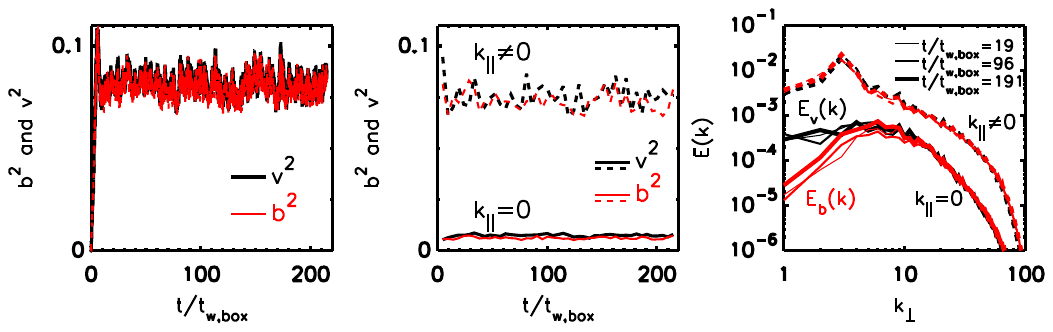}
\caption{No explicit zero-frequency-mode driving. We only drive velocity modes with finite $k_\|$ (i.e., $k_\|\neq 0$).
We do not observe inverse cascade. Apart from no zero-frequency-mode driving, numerical setup for  Run REF1 is virtually identical to that for IK3R2. (Left) Time evolution of $v^2$ and $b^2$. (Middle) Negligible amount of global $k_\|=0$ modes (see solid curves).
(Right) Energy spectra. We do not observe a sign of inverse cascade.
   }
\label{fig:noZero}
\end{figure*}

\subsection{Dependence of $b^2/v^2$ on $M_{A,3D}$}  \label{sect:b2v2}

 When inverse cascade occurs, what will be the magnetic-to-kinetic energy ratio ($b^2/v^2$) as a function of $M_{A,3D}$?
 In Figure \ref{fig:summary}, we plot the relation between $b^2/v^2$ and $M_{A,3D}$ for runs that undergo inverse cascade.
 We measure the quantities after $v^2$ reaches saturation.
 
 Incompressible runs with $k_f\sim 3.3$ (i.e., IK3R1, IK3R2, and IK3R3; green lines) follow the relation
 \begin{equation}
    b^2/v^2 \propto M_{A,3D}^2
\end{equation}
very well.
This is because $v^2$ at saturation is almost constant in the runs (see left three panels in Figure \ref{fig:time} or Table 1). 
Indeed, if $v^2$ varies only weakly, we have the empirical relation:
\begin{equation}
   \frac{ b^2}{v^2} \sim  \frac{ b^2/B_0^2 }{ v^2/B_0^2 } \propto b^2/B_0^2 \propto M_{A,3D}^2,
\end{equation}
where we use the fact that $B_0=1$ in the incompressible simulations.

The approximate empirical quadratic dependence is 
 not restricted to a single incompressible sequence of $k_f\sim 3.3$.
  It is also seen in the \(k_f\sim 10.1\) incompressible runs (thick black line) and approximately in the compressible \(k_f\sim 3.3\) runs (blue line) that exhibit inverse transfer. The \(k_f\sim 1.4\) sequence is noticeably shallower; in these runs the forcing scale is already close to the box scale, leaving little scale separation for development of an inverse range. We therefore regard \(b^2/v^2\propto M_{A,3D}^2\) as a useful empirical description of the condensate regime when adequate scale separation exists, rather than as a universal scaling established by the present simulations.

\subsection{Importance of global $k_\|=0$ velocity driving} \label{sect:effOfDriv}

In the present Fourier-driven simulations, the global $k_\|=0$ velocity provides a particularly transparent and directly measurable subset of such slowly varying motions. However, we emphasize that global $k_\|=0$ velocity is not a complete definition of the quasi-2D component: the dynamically relevant parallel direction is the scale-dependent local magnetic field. A global $k_\|=0$ mode can have finite variation along a tilted local field, while a mode with nonzero global $k_\|$ can vary only weakly along a particular local field segment. We therefore use the global $k_\|=0$ power as a numerical diagnostic and direct forcing source for long-coherence motions.

Will we have inverse cascade even if we do not drive  the global $k_\|=0$ velocity?
To answer this question, we perform a simulation (REF1) in which we do not drive the global $k_\|=0$ velocity.
Other simulations setups are virtually identical to those of IK3R2.
Figure \ref{fig:noZero} shows that we do not have inverse cascade if we do not drive the global $k_\|=0$  velocity.
In the left panel, we plot time evolution of $v^2$ and $b^2$ for Run REF1.
We observe a rough energy equipartition between kinetic and magnetic energies.
The middle panel clarifies that most energy resides in modes with finite $k_\|$ and there is a rough energy equipartition between kinetic and magnetic energies.
It also shows that generation of zero-frequency-modes is not efficient.
Note that zero-frequency-mode velocity (black solid curve) does not increase.
In the right panel, we plot energy spectra for 3 time points after saturation: $t/t_{w,box} \approx$ 19, 96, and 191.
Black and red curves are for velocity and magnetic field, respectively.
Upper curves (i.e., dashed curves) are for $k_\|\neq 0$ and lower ones (i.e., solid curves)  for $k_\|=0$.
We do not see any sign of inverse cascade in progress.

REF1 provides an important qualification to the finite-box criterion. Its value of \(L_{\rm box}/L_{\rm cas}\) lies in the regime where the corresponding standard Fourier-driven run exhibits strong inverse transfer, yet removing direct forcing of the global \(k_\parallel=0\) velocity suppresses the inverse component. Thus a small value of \(L_{\rm box}/L_{\rm cas}\) does not by itself generate a substantial condensate in these simulations. The forcing must populate a sufficiently long-parallel-coherence velocity component, either directly or through nonlinear transfer.

At the same time, REF1 should not be interpreted as proving that inverse transfer requires direct forcing of the exact global \(k_\parallel=0\) Fourier plane in general. Global \(k_\parallel=0\) is only one realization of long parallel coherence. Localized real-space forcing, anisotropic forcing, or nonlinear stresses can in principle populate motions that vary weakly along the local magnetic field without belonging exactly to the global \(k_\parallel=0\) plane. REF1 therefore demonstrates the importance of the long-coherence source for the particular Fourier forcing used here, rather than establishing a universal forcing requirement.

Note that Figure \ref{fig:noZero} confirms that forward cascade develops in weak MHD turbulence even if we do not drive  the global $k_\|=0$ velocity (see, for example, \citealt{Perez_2008} for an earlier demonstration).
In Run REF1, we drive the fluid in the wavenumber range $2.5 \leq k \leq 4.0$.
The right panel of Figure \ref{fig:noZero} shows that small-scale fluctuations are produced by forward cascade.
In fact, forward cascade in weak MHD turbulence does not require direct forcing of the global $k_\|= 0$ plane; the dynamically relevant interactions are organized relative to the local magnetic field and involve motions with sufficiently long parallel coherence\footnote{
   Imagine velocity vectors similar to those in Figure \ref{fig:exp}(f), but oriented with respect  to the local mean magnetic field instead of the global one.
   }.

\subsection{Real-space driving and global $k_\|=0$ velocity}
Localized real-space driving may also have a nonzero long-parallel-coherence component. For statistically independent outer-scale forcing elements, averaging along a finite parallel interval gives the order-of-magnitude estimate in Equation (\ref{eq:2Dv}) for the box-parallel mean of the applied velocity forcing. This estimate should not be identified with the total quasi-2D feed: nonlinear stresses from the developed 3D turbulence can also generate slowly varying velocity, and neither contribution is calibrated by the Fourier-driven simulations considered here.

 \subsection{Astrophysical implications}
The inverse transfer demonstrated here is a property of a periodic system in which large-scale kinetic energy cannot freely leave the domain. 
Similar quasi-2D dynamics may occur in astrophysical systems if the driving supplies motions with long coherence along the local magnetic field and magnetic stresses do not rapidly transfer their energy back into 3D turbulence. 
Whether this produces a persistent large-scale condensate is a separate question because real boundaries can allow the inverse-transferred energy to escape.

Thin accretion disks and strongly magnetized molecular-cloud regions are examples in which geometrical confinement or small field-line wandering may favor slowly varying motions. The present simulations suggest that such systems are worth investigating, but the condition $L_{system}\lesssim L_{cas}$ by itself is not sufficient to predict an astrophysical condensate. The driving geometry, local magnetic-field structure, boundary conditions, and lifetime of the system must also be considered. 

\subsection{Unresolved issues in this paper }

The present study is intended primarily to establish the numerical phenomenology. The simulations demonstrate inverse transfer of perpendicular kinetic energy into the global \(k_\parallel=0\) sector, approximate kinetic--magnetic equipartition of the finite-\(k_\parallel\) Alfv\'enic fluctuations, a finite-box transition organized by \(L_{\rm box}/L_{\rm cas}\), sensitivity to the forcing of long-parallel-coherence velocity, and an approximate \(b^2/v^2\propto M_{A,3D}^2\) relation in several condensate sequences.

These results leave several dynamical questions that cannot be answered from the present simulations alone. In particular, a global \(k_\parallel=0\) decomposition does not determine the slowly varying component relative to the local magnetic field; nor does it by itself determine the rate at which kinetic energy enters that component, the rate at which it is transferred back into 3D turbulence, or the mechanism that fixes the saturated condensate amplitude. The companion theoretical study (Lazarian \& Cho 2026) develops a local-field interpretation of these processes and considers the saturation and boundary dependence of the velocity condensate

\section{Conclusion}

We have numerically studied inverse kinetic-energy transfer in velocity-driven weak MHD turbulence in a triply periodic domain. The simulations show that the finite parallel extent of the domain ($L_{box}$) becomes dynamically important when \(L_{\rm box}\) is sufficiently small compared with the weak-cascade interaction length \(L_{\rm cas}\). For the Fourier forcing considered here, this regime can develop a large kinetic excess through inverse transfer of perpendicular velocity in the global $k_\|=0$ sector.
The principal numerical results are as follows. 

First, the kinetic excess is strongly concentrated in the perpendicular components of the global \(k_\parallel=0\) velocity, whereas finite-\(k_\parallel\) Alfv\'en and pseudo-Alfv\'en fluctuations remain close to kinetic--magnetic equipartition (see Section \ref{sect:41} and Figure \ref{fig:inv}). The total inequality \(v^2>b^2\) therefore does not imply a comparable violation of Alfv\'enic equipartition in the ordinary 3D turbulent component.

Second, the transition is organized by the ratio \(L_{\rm box}/L_{\rm cas}\) (see Equations (\ref{eq:condi3}) and (\ref{eq:condi2})). The transition intervals obtained from the three incompressible forcing-scale sequences overlap and are consistent with a transition at a value of order a few tenths. The present sampling does not establish a universal critical value.

Third, finite-box ordering alone is not sufficient. In REF1, removal of direct forcing of the global \(k_\parallel=0\) velocity suppresses the inverse transfer despite otherwise similar parameters (see Section \ref{sect:effOfDriv} and Figure \ref{fig:noZero}). Thus, for the forcing considered here, development of the condensate requires both favorable finite-box ordering and population of a long-parallel-coherence velocity component.

Finally, in several sequences exhibiting inverse transfer, the saturated magnetic-to-kinetic energy ratio approximately follows \(b^2/v^2\propto M_{A,3D}^2\), while the sequence with the driving scale closest to the box scale shows a shallower dependence (see Section \ref{sect:b2v2} and Figure \ref{fig:summary}). This scaling should therefore be regarded as an empirical property of the resolved condensate regime rather than a universal law.

These results establish the numerical ingredients of the phenomenon but do not determine the local-field structure, leakage rate, or saturation mechanism of the slowly varying component. These questions are developed in the companion theoretical study.

\section*{}
JC's work was supported by the National Research Foundation of Korea(NRF) grant 
funded by the Korea government(MSIT) (RS-2026-25492565). 
A.L. acknowledges the support of NSF grants AST 2307840 and NASA SEP860 80NSSC25K0067.





\end{document}